\documentclass[12pt]{article}
\usepackage[utf8]{inputenc}
\usepackage{graphicx} 
\usepackage{xcolor}
\usepackage[top = 1 in, bottom = 1 in , left= 1 in, right = 1 in]{geometry}
\usepackage[numbers,sort&compress]{natbib}
\usepackage{todonotes}
\usepackage{soul}
\setstcolor{red}
\usepackage{array,makecell,booktabs,tabularx}
\usepackage{float}
\usepackage{amsmath,amssymb,amsfonts,bm}
\usepackage{empheq}
\usepackage{subfigure}
\usepackage{array,threeparttable}
\usepackage{multirow}
\usepackage{booktabs}
\usepackage{siunitx}
\usepackage{authblk}
\usepackage{setspace}
\usepackage{caption}
\providecommand{\keywords}[1]
{
  \small	
  \textbf{\textbf{Keywords: }} #1
}

\title{Direct estimation of closely spaced natural frequencies using complex frequency mappings}

\author[1]{Wenbo Li}
\author[1]{Muhammad Abdullah Sheeraz}
\author[1]{Raj Kumar Pal}

\affil[1]{J. Mike Walker '66 Department of Mechanical Engineering, Texas A\&M University, College Station, TX 77843, USA}

\begin{document}
\maketitle
\doublespacing

\begin{abstract}

Resonance peaks due to closely spaced natural frequencies can merge due to damping in the frequency response function (FRF), making direct identification of their natural frequencies challenging without prior information. We introduce a mapping and use it to construct an FRF over the complex frequency plane. 
This mapping, termed complex frequency mapping, allows us to define and construct the structure's effective response to excitation at a complex valued frequency. We show how it enables a direct identification of multiple modes whose resonance peaks merge. The process involves sweeping over a single mapping parameter to identify complex valued poles in the FRF. 
Simulations and experiments on two coupled cantilever beams demonstrate that the new FRF enables direct identification of closely spaced modes. The corresponding natural frequencies can be accurately extracted without requiring prior modal information or iterative curve fitting algorithms. The extracted modal properties differ by less than 2\% from those obtained through rational FRF fitting. This method provides a direct approach to vibration-based parameter identification, structural health monitoring, sensing, and nondestructive evaluation of damped  structures.

\end{abstract}


\section{Introduction}
Natural frequency measurement is a primary tool in vibration-based system identification, structural health monitoring,  as well as nondestructive evaluation of mechanical, aerospace, or civil engineering structures \cite{verboven2002autonomous,peeters2003comparative,magalhaes2011explaining,li2023time,farrar2025past,dederichs2025damage,fu2025tracking,azhar2024recent,chaupal2023review}. 
In structures with closely spaced natural frequencies, damping broadens the resonance peaks and can couple their corresponding modes. Over the past few decades, a wide range of approaches have been developed for extracting modal information from vibration data. Existing modal identification methods can be broadly divided into two main categories: time domain and frequency domain. In time domain methods, the measured free decay or ambient response is represented as a superposition of damped complex exponentials. Modal parameters are obtained through exponential fitting or state space realization. Representative examples include Prony type analysis, the Eigensystem Realization Algorithm, and stochastic subspace-identification methods \cite{hauer2002application,juang1985eigensystem,caicedo2011practical,peeters1999reference,yang2025interval,sales2025improved,tomassini2025fast,cao2025compressive,zhang2024closely,wei2024lightweight,feng2023automatic}. In contrast, frequency domain methods estimate modal parameters from FRFs obtained under harmonic or broadband excitation, often through rational function or polynomial curve fitting of the transfer function \cite{peeters2004polymax,el2013fast,steffensen2025variance,seymour2023improved,vanderhulst2026structured,uradnicek2025enhancing,amador2024subspace,amador2023robust,hizal2023frf}. The aforementioned methods typically extract the natural frequencies of individual modes from merged resonance peaks by specifying the number of modes. They either rely on prior knowledge of system parameters or employ sophisticated iterative curve fitting algorithms. Since these approaches often rely heavily on the experience of the analyst or computationally intensive processing, their practical applicability in the identification of closely spaced structural modes is limited. This challenge motivates the search for a method capable of estimating natural frequencies directly from measured data.

Over the past two decades, an emerging body of work has focused on achieving unconventional wave phenomena in various physical domains \cite{schurig2006metamaterial,zhang2011broadband,susstrunk2015observation}. Examples include frequency-dependent wave steering, subwavelength focusing, and superoscillations \cite{esfahlani2016acoustic,rong2020frequency,lerosey2007focusing,lemoult2011acoustic,rogers2012super,eliezer2017breaking}. These phenomena are achieved by altering the spatial distribution of material or the temporal excitation form \cite{yu2011light,mccabe2011spatio,baranov2017coherent}. A recent line of work in this category is exciting structures using complex frequency waves. 
Compared with conventional harmonic excitation, complex frequency excitation extends a real valued angular frequency $\omega$ to $\widetilde{\omega}=\omega+i\Omega$. The analogue of harmonic excitation is then $e^{i\widetilde{\omega}t}=e^{-\Omega t}e^{i\omega t}$, where the real part $\omega$ is the oscillation angular frequency and the imaginary part $\Omega$ introduces an exponential amplitude modulation.
Such excitations can lead to unusual wave and resonance phenomena in photonics, plasmonics, acoustics, and elastodynamics \cite{kim2025complex,guan2024compensating,an2025complex,trivedi2025selective,sweeney2020theory,krasnok2026chirped,huang2026fingerprint,xue2026lasing,zhang2026virtual,trivedi2025invisible,maddi2025direct,loulas2025analytic,zeng2024synthesized,zouros2024anisotropic,gao2024controlling}. For example, they have been used to overcome the effect of dissipation losses in light scattering to achieve super-resolution imaging \cite{guan2023overcoming,kim2023loss}, and to realize transient energy trapping in elastic plates \cite{rasmussen2023lossless}. Compared with conventional harmonic excitations, complex frequency excitations are asymmetric in loading and unloading due to the changing amplitude in each cycle. This asymmetry introduces an effective gain or loss into the system, extending its accessible dynamical behavior, for instance, enhanced scattering beyond the original limitations in specific directions~\cite{kim2022beyond}.

Sharpening the resonance peaks provides a direct and effective means of resolving merged resonances and accurately extracting their corresponding natural frequencies. Recently, the authors demonstrated that carefully designed complex frequency excitations can significantly narrow their resonance peaks without altering anything in the structure~\cite{li2025effective}. However, this work was for a single degree of freedom system and it required prior knowledge of the system parameters, such as the natural frequencies and damping ratios, to determine the complex frequency excitation. For a multi-degree-of-freedom (MDOF) system, different modes generally have different damping ratios and natural frequencies. A single complex excitation with a specific imaginary frequency $\Omega$ therefore cannot, in general, simultaneously sharpen the resonance peaks of multiple modes sufficiently for their separation. 
Multiple complex frequency excitations with different $\Omega$ values require repeated measurements and analyses, imposing a substantial experimental burden in practical applications. For higher order modes, resonance sharpening typically requires a larger $\Omega$. The corresponding complex frequency excitation decays rapidly over a few cycles of oscillation before $e^{-\Omega t}$ becomes dominated by noise. Thus it is difficult to generate data of sufficient duration accurately in experiments.

To overcome these obstacles, we propose a mapping, called complex frequency mapping, to construct an FRF over the complex frequency plane.
This method removes the requirement of applying various exponentially decaying excitations. Our idea is inspired by the recent work of Guan \cite{guan2024compensating}, where multiple harmonics were used to construct the response to a complex frequency excitation. We apply a single arbitrary broadband excitation covering the frequency range of interest and measure the corresponding response. From this single experiment, the proposed mapping transforms the actual excitation and its response into an equivalent complex frequency excitation and its corresponding response. A family of FRFs is obtained by a parameter sweep over the imaginary component $\Omega$ of frequency to construct the FRF over the complex frequency plane. We will show how, in the FRF over the complex frequency plane, closely spaced resonance peaks that originally merge because of damping are separated, enabling direct extraction of the natural frequency associated with each mode.

The remainder of this paper is organized as follows. Section~\ref{complex frequency excitation framework and mapped FRF} presents the complex frequency mapping framework to extract natural frequencies from the resulting FRF. Section~\ref{Results} presents numerical simulations demonstrating the reconstruction of the FRF over the complex frequency plane, along with experimental validation on a mechanical structure. Finally, the conclusions are discussed in Section~\ref{Conclusions}.

\section{Theory: complex frequency mapping framework}
\label{complex frequency excitation framework and mapped FRF}

In this section, we formulate the complex frequency mapping framework for a general linear second-order MDOF system. Our idea is to introduce an FRF over the complex frequency plane, where $\widetilde{\omega}=\omega+i\Omega$ denotes the complex frequency, with $\omega\in\mathbb{R}$ the real angular frequency and $\Omega\in\mathbb{R}$ is its imaginary counterpart. When $\Omega > 0$, it is the amplitude decay rate of an excitation $e^{i\widetilde{\omega} t}$. We first introduce the conventional FRF of a physical system. Then, we define the complex frequency mapping operator $T_{\Omega}[\cdot]=e^{\Omega t}(\cdot)$. We show that the mapped response under the mapped excitation corresponds to the behavior of an equivalent system. The FRF of this equivalent system is referred to as the mapped FRF. By scanning $\Omega$, a series of mapped FRFs corresponding to different equivalent systems can be obtained and assembled in the complex frequency plane to construct a new FRF. We show how this new FRF can successfully distinguish closely spaced modes compared with the conventional FRF.

\begin{figure}[H]
	\makeatletter
	\renewcommand{\fnum@figure}{Fig. \thefigure.\@gobble}
	\makeatother
	\centering
	\includegraphics[scale=0.8]{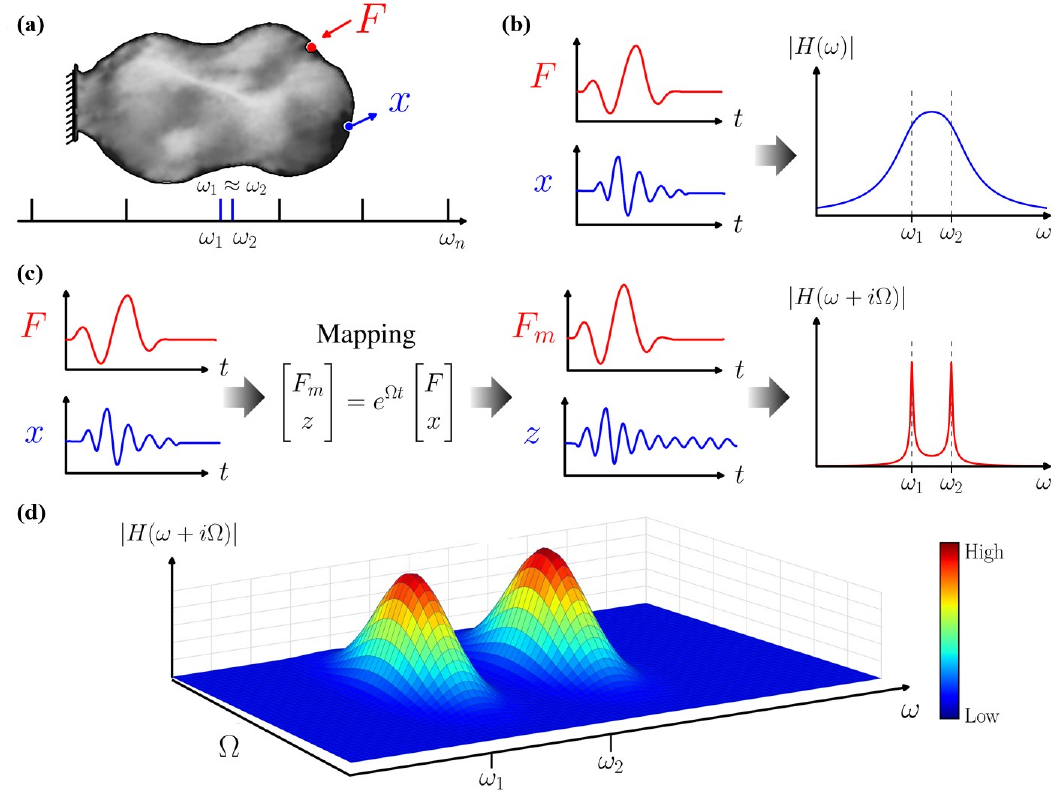}
	\caption{Principle of the proposed complex frequency mapping framework.
(a) Elastic structure with closely spaced modal frequencies.
(b) Conventional FRF obtained from the original input-output data.
(c) The mapped FRF is reconstructed by applying the mapping operation to both the excitation and response.
(d) Scanning the imaginary component $\Omega$ produces a family of mapped FRFs and forms a new FRF over the complex frequency plane.}
	\label{fig2-1}
\end{figure}

The procedure is summarized in Fig.~\ref{fig2-1}. A broadband excitation $F(t)$ is applied to a structure with closely spaced modal frequencies, and the response $x(t)$ is measured. The conventional FRF obtained from these signals exhibits merged resonance peaks. Multiplying both signals by $e^{\Omega t}$ gives the mapped excitation $F_{\mathrm m}(t)$ and response $z(t)$, from which the mapped FRF $H_{\mathrm m}(\omega;\Omega)=H(\omega+i\Omega)$ is obtained. Its resonance peaks sharpen as $\Omega$ approaches the corresponding modal decay rates. Scanning $\Omega$ constructs the FRF $H(\omega+i\Omega)$ over the complex frequency plane. The peaks in its magnitude are identified with modal properties: damped natural frequency and damping ratio.

\subsection{Conventional FRF of an MDOF system}
\label{Conventional FRF of an underdamped system}
We consider a linear elastic structure that is subject to external excitation. The resulting displacement field is measured at a few locations along with the force at the excitation location. The structure's governing equation may be expressed in discrete form as 
\begin{equation}
    \mathbf{M}\ddot{\mathbf{q}}(t)
    +\mathbf{C}\dot{\mathbf{q}}(t)
    +\mathbf{K}\mathbf{q}(t)
    =
    \mathbf{B}\mathbf{F}(t),
    \label{eq1-1}
\end{equation}
It is a second order multi-degree of freedom (MDOF) linear time-invariant system. Here $\mathbf{q}(t)\in \mathbb{R}^{n}$ is the generalized displacement vector, $\mathbf{F}(t)\in \mathbb{R}^{m}$ is the applied external force, and $\mathbf{M}$, $\mathbf{C}$, and $\mathbf{K}$ are the mass, damping, and stiffness matrices, respectively. The matrix $\mathbf{B}$ specifies the force input locations. The vector $\mathbf{x}(t)$ of measured outputs at discrete locations is expressed as 
\begin{equation}
    \mathbf{x}(t)=\mathbf{L}\mathbf{q}(t).
    \label{eq1-2}
\end{equation}
The matrix $\mathbf{L}$ relates the output locations and measured coordinates. The same formulation can be extended to velocity or acceleration outputs using the corresponding output operators.
Assuming zero initial conditions, the conventional Fourier domain input-output relation is $\mathbf{X}(\omega)=\mathbf{H}_0(\omega)\mathbf{F}(\omega)$. 

If the natural frequencies are sufficiently separated, then we get $N$ peaks in the FRF corresponding to the $N$ modes. When there is negligible damping, the peaks are sharp and clearly resolved. Under higher damping, the resonant peaks become broader and their amplitude decreases. The corresponding mode shapes are orthogonal only if the damping matrix is a linear combination of mass and stiffness matrices, \textit{i.e.,} under Rayleigh damping \cite{ewins2000modal}. If not, which is the case in general, the modes are complex valued and non-orthogonal. In such structures, if two or more natural frequencies are closely spaced, the corresponding modes become coupled by damping. The peaks of multiple frequencies can merge into a single broad peak in the FRF, making their identification hard. A brief explanation for merged peaks is provided in Sec.~\ref{Interpretation for merged resonance peaks} and an example is given in Sec.~\ref{Numerical simulations} with a 2-DOF discrete system. 

To address this challenge of clearly resolving the modal properties of such coupled modes, our idea is to allow the frequency to formally be a complex number $\widetilde{\omega}=\omega+i\Omega$ and seek the poles of the resulting transfer function in the complex frequency plane. The transfer matrix $H_0(\omega)$ can be formally extended to complex frequency $\widetilde{\omega}$ as 
\begin{equation}
    \mathbf{H}(\widetilde{\omega})
   = 
    \mathbf{L}
    \left(
    -\widetilde{\omega}^{\,2}\mathbf{M}+ i\widetilde{\omega}\mathbf{C}+\mathbf{K}
    \right)^{-1}
    \mathbf{B}.
    \label{eq1-4}
\end{equation}
The conventional FRF is obtained by restricting $\widetilde{\omega}$ in Eq.~\eqref{eq1-4} to the real-frequency axis and is denoted by $\mathbf{H}_0(\omega)$. The physical interpretation of the imaginary component $\Omega$ of frequency and $H(\widetilde{\omega})$ is discussed later in this section. Note that although the transfer function depends on the choice of excitation $\mathbf{B}$ and sensor $\mathbf{L}$ locations, the poles of $\mathbf{H}(\widetilde{\omega})$ are intrinsic properties of the structure, related to its natural frequencies and damping as evident from Eq.~\eqref{eq1-4}. These poles and the corresponding complex-valued mode shapes are given by the solution of the polynomial eigenvalue problem
\begin{equation}
    [-\widetilde{\omega}^{\,2}\mathbf{M}+i\widetilde{\omega}\mathbf{C}+\mathbf{K}]\mathbf{u}=\mathbf{0}. 
\end{equation}
Later in this section, we will present an approach to extract these poles from experimentally measured transfer function. 

\subsection{Complex frequency mapping}
\label{complex frequency excitation and signal mapping}

We start by discussing the physical and mathematical meaning of complex valued frequencies. Then we introduce the mapping that is used to construct an FRF over the complex frequency plane. The conventional FRF is defined for steady state vibration under harmonic excitations of the form $F_0 e^{i\omega t}$. Extending the real angular frequency to $\widetilde{\omega}=\omega+i\Omega$ gives the complex frequency excitation
\begin{equation}
    \mathbf{F}(t) = \mathbf{F}_0 e^{i\widetilde{\omega}t} = e^{-\Omega t} \mathbf{F}_0 e^{i\omega t}. 
\end{equation}
For $\Omega>0$, the excitation decays exponentially, and the response does not approach a constant amplitude harmonic steady state. Let us derive the equivalent steady state response under this excitation. To this end, 
we define the mapping operator $T_{\Omega}$ as
\begin{equation}
    T_{\Omega}[\mathbf{g}(t)] = e^{\Omega t}\mathbf{g}(t).
    \label{eq1-7}
\end{equation}
where $\mathbf{g}(t)$ is an arbitrary function of time. We apply this mapping $T_{\Omega}$ to both the actual excitation $\mathbf{F}(t)$ and the measured output $\mathbf{x}(t)$ to get the mapped excitation $\mathbf{F}_{\mathrm m}(t)$ and mapped output $\mathbf{z}(t)$. These quantities are given by
\begin{equation}
    \mathbf{F}_{\mathrm m}(t)=T_{\Omega}[\mathbf{F}(t)]=e^{\Omega t}\mathbf{F}(t),
    \label{eq1-11}
\end{equation}
\begin{equation}
    \mathbf{z}(t)=T_{\Omega}[\mathbf{x}(t)]=e^{\Omega t}\mathbf{x}(t).
    \label{eq1-12}
\end{equation}

Let us derive a formal expression for the transfer function $\mathbf{H}_{\mathrm m}(\omega;\Omega)$ between the mapped variables before giving its interpretation in Sec.~\ref{Pole-shifting interpretation and effective damping}. It is given by
\begin{equation}
\label{eq1-2-9}
    \mathbf{Z}(\omega;\Omega)=\mathbf{H}_{\mathrm m}(\omega;\Omega)\mathbf{F}_{\mathrm m}(\omega;\Omega),
\end{equation}
where $\mathbf{Z}(\omega;\Omega)$ and $\mathbf{F}_{\mathrm m}(\omega;\Omega)$ are the Fourier transforms of the corresponding functions of time.
From Eqs.~\eqref{eq1-11} and \eqref{eq1-12}, these Fourier transforms are
\begin{equation}
\label{eq1-2-10}
    \mathbf{Z}(\omega;\Omega)=\mathbf{X}(\omega+i\Omega),
    \qquad
    \mathbf{F}_{\mathrm m}(\omega;\Omega)=\mathbf{F}(\omega+i\Omega). 
\end{equation}
Next, extending the transfer function definition 
$\mathbf{X}(\omega) =\mathbf{H}(\omega)\mathbf{F}(\omega)$ to complex frequencies $\widetilde{\omega} = \omega + i\Omega$, we may formally write
\begin{equation}
\label{eq1-2-11}
    \mathbf{X}(\omega+i\Omega)
    =
    \mathbf{H}(\omega+i\Omega)\mathbf{F}(\omega+i\Omega).
\end{equation}
Combining Eqs.~\eqref{eq1-2-10} and \eqref{eq1-2-11}, and comparing with Eq.~\eqref{eq1-2-9}, we get
\begin{equation}
   \mathbf{H}_{\mathrm m}(\omega;\Omega)=\mathbf{H}(\omega+i\Omega).
   \label{eq_H_m}
\end{equation}
For a fixed $\Omega$, the mapped FRF $\mathbf{H}_{\mathrm m}(\omega;\Omega)$ thus gives a slice of the plane $\mathbf{H}(\widetilde{\omega})$ along the line $\mathrm{Im}(\widetilde{\omega})=\Omega$ in the complex frequency plane.

\subsection{Mapped system: FRF and physical interpretation}
\label{Pole-shifting interpretation and effective damping}
We show that, after a change of basis, the resulting mapped FRF $\mathbf{H}_m(\omega;\Omega)$
corresponds to the FRF of a new equivalent system with modified stiffness and damping. Let us express the governing
equation in a new basis $\mathbf{r}(t)$, obtained by the following change of variable of
the generalized displacement:
\begin{equation}
    \mathbf{r}(t)=e^{\Omega t}\mathbf{q}(t)
    , \quad
    \mathbf{q}(t)=e^{-\Omega t}\mathbf{r}(t).
\end{equation}
Substituting this relation into Eq.~\eqref{eq1-1} and using Eq.~\eqref{eq1-11}: $\mathbf{F}(t)=e^{-\Omega t}\mathbf{F}_{\mathrm m}(t)$ yields
\begin{equation}
    \mathbf{M}\ddot{\mathbf{r}}(t)
    +
    \left(\mathbf{C}-2\Omega\mathbf{M}\right)\dot{\mathbf{r}}(t)
    +
    \left(\mathbf{K}-\Omega\mathbf{C}+\Omega^2\mathbf{M}\right)\mathbf{r}(t)
    =
    \mathbf{B}\mathbf{F}_{\mathrm m}(t).
    \label{eq1-19}
\end{equation}

Let us determine the transfer function of this system when subjected
to the external force $\mathbf{F}_{\mathrm m}(t)$ in the new basis, with measurements taken at the same locations
as in the conventional case, \textit{i.e.,} they are defined by the mappings
$\mathbf{B}$ and $\mathbf{L}$, respectively. The measured output in this new basis is thus
$\mathbf{L}\mathbf{r}(t)
    =
    \mathbf{L}e^{\Omega t}\mathbf{q}(t)
    =
    e^{\Omega t}\mathbf{x}(t)
    =
    \mathbf{z}(t)$, 
from Eq.~\eqref{eq1-12}.
We thus note that the excitation force and output displacement of the 
system in the new basis are $\mathbf{F}_{\mathrm m}(t)$ and $\mathbf{z}(t)$, respectively. Therefore, for an external force $F(t) = F_0 e^{i\widetilde{\omega} t}$ with complex frequency $\widetilde{\omega} = \omega+ i\Omega$ applied on the system in the original $\mathbf{q}$ basis, the mapped force is $F_m(t) = F_0 e^{i\omega t}$, \textit{i.e.,} a harmonic force. The mapped input-output pair $(\mathbf{F}_{\mathrm m},\mathbf{z})$ thus gives the harmonic response of an equivalent system $\mathbf{M}\ddot{\mathbf{r}}(t)+\mathbf{C}_\Omega\dot{\mathbf{r}}(t)+\mathbf{K}_\Omega\mathbf{r}(t)=\mathbf{B}\mathbf{F}_{\mathrm m}(t)$ with damping matrix $\mathbf{C}_\Omega=\mathbf{C}-2\Omega\mathbf{M}$ and stiffness matrix $\mathbf{K}_\Omega=\mathbf{K}-\Omega\mathbf{C}+\Omega^2\mathbf{M}$.
We hereby call this equivalent system the mapped system.

A complex frequency excitation in the original basis is thus equivalent to a constant amplitude harmonic excitation in the mapped system. When the mapped transient response decays, the mapped output also approaches a harmonic steady state. The mapped FRF is defined using the mapped excitation and its steady-state response. 
The transfer matrix $\mathbf{H}_{\mathrm m}(\omega;\Omega)$ of the mapped system is thus
\begin{equation}
    \begin{aligned}
\mathbf{H}_{\mathrm m}(\omega;\Omega)
&=\mathbf{L}
\left[
-\omega^2\mathbf{M}
+i\omega\mathbf{C}_\Omega
+\mathbf{K}_\Omega
\right]^{-1}
\mathbf{B}
\\
&=
\mathbf{L}
\left[
-\omega^2\mathbf{M}
+i\omega\left(\mathbf{C}-2\Omega\mathbf{M}\right)
+\left(\mathbf{K}-\Omega\mathbf{C}+\Omega^2\mathbf{M}\right)
\right]^{-1}
\mathbf{B}
\\
&=
\mathbf{L}
\left[
-(\omega+i\Omega)^2\mathbf{M}
+i(\omega+i\Omega)\mathbf{C}
+\mathbf{K}
\right]^{-1}
\mathbf{B} =  \mathbf{H}(\widetilde{\omega})  .
\end{aligned}
    \label{eq1-22}
\end{equation}
The last equality is obtained by extending the domain of transfer matrix to the complex frequency plane. 
Eqs.~\eqref{eq1-19}-\eqref{eq1-22} show that a complex frequency excitation may be viewed as a harmonic excitation on an equivalent system with different damping and stiffness matrices. The physical system is not modified, but the mapped input-output response behaves as if the system dynamics had been reconfigured.

We now consider the system's transfer matrix $\mathbf{H}(\widetilde{\omega})$. It can be regarded as a complex-valued function defined over the complex frequency plane. The system's modal poles are given by the polynomial $\det[-\widetilde{\omega}^{\,2}\mathbf{M}+i\widetilde{\omega}\mathbf{C}+\mathbf{K}]=0$.
Let $p_r=\omega_r+i\Omega_r^*$, $r=1,\ldots,N$, denote the zeros of this polynomial in $\widetilde{\omega}$. 
Here, $\omega_r$ is the damped natural frequency and $\Omega_r^*>0$ is the modal decay rate.
The idea is to determine $\mathbf{H}_{\mathrm m}(\omega;\Omega)$ for $\Omega$ sufficiently close to $\Omega_r^*$, so we can identify the pole from a sharp peak in the FRF. This direct identification of poles forms the basis of the proposed method.

However, without prior knowledge of the modal parameters, $\Omega$ cannot be directly chosen to be close to $\Omega_r^*$. To solve this problem, we do not apply any exponentially decaying excitations of the form $e^{-\Omega t}$. Instead, a reasonably broadband excitation $F(t)$ in the frequency range of interest is applied and the response $x(t)$ is measured. We treat $\Omega$ as a variable to obtain $F_m(t)$ and $z(t)$, and use them to construct a family of mapped FRFs. These FRFs are combined to construct $\mathbf{H}(\widetilde{\omega})$ over the complex frequency plane. We scan $\Omega$ to reconstruct the complete transfer matrix $\mathbf{H}(\widetilde{\omega})$ and locate its poles. For a selected input-output channel $(k,l)$, the magnitude $\left|H_{kl}(\omega+i\Omega)\right|$ forms a 2D surface with coordinates $(\omega,\Omega)$. The magnitude $\left|H_{0,kl}(\omega)\right|$ of conventional FRF is given by the boundary slice of this 2D surface at $\Omega=0$.


\subsection{Regimes of merged resonance peaks and separated poles}
\label{Interpretation for merged resonance peaks}

We now explain how the FRF over the complex frequency plane separates resonance peaks that overlap in the conventional FRF.
We first discuss reasons and identify the parameters that determine if closely spaced resonance peaks merge in the conventional FRF, resulting in only a single local maximum. The physical meaning of the FRF over the complex plane follows directly from the pole expansion of the transfer function. Consider two simple poles $p_1$, $p_2$, closely located at
\begin{equation}
    p_1=\omega_1+i\Omega_1^{*},\ \ \ \ p_2=\omega_2+i\Omega_2^{*},
    \label{eq2-7}
\end{equation}
To illustrate the merging of resonance peaks, let us consider the neighborhood in the complex frequency plane containing these two poles. The transfer function of the selected input-output channel can be written as
\begin{equation}
    H_{kl}(\widetilde{\omega})
    =
    \frac{C_1}{\widetilde{\omega}-p_1}
    +
    \frac{C_2}{\widetilde{\omega}-p_2}
    +
    H_{kl,\mathrm{reg}}(\widetilde{\omega}),
    \label{eq2-8}
\end{equation}
where $C_1$ and $C_2$ are the residues associated with the channel $(k,l)$ and $H_{kl,\mathrm{reg}}(\widetilde{\omega})$ is analytic. Consider the following simplified case of Eq.~\eqref{eq2-8}: $\Omega_1^* \approx \Omega_2^*=\Omega^*>0$ and $C_1 \approx -C_2=-C$. Note that $H_{kl,\mathrm{reg}}$ is bounded and we assume it to be negligible near the poles. 
Let us denote $\Delta \omega = (\omega_2 - \omega_1)/2 \geq 0$ and use $u=\omega-(\omega_1 + \omega_2)/2$ as the real frequency coordinate in the FRF for brevity of expressions below. The conventional FRF can be written as
\begin{equation}
        H(\omega) = \frac{C}{u + \Delta \omega - i\Omega^*} - \frac{C}{u - \Delta \omega - i\Omega^*} = \frac{-2C\Delta \omega}{(u - i\Omega^*)^2 - \Delta \omega^2}.
    \label{eq2-5-1}
\end{equation}
Therefore, the squared magnitude of $H(\omega)$ can be expressed as
\begin{equation}
    |H_{0,kl}(\omega)|^2 = \frac{4|C|^2\Delta \omega^2}{D_0(u)},
    \label{eq2-5-2}
\end{equation}
where $D_0(u) = \left[(u + \Delta \omega)^2 + (\Omega^*)^2\right] \left[(u - \Delta \omega)^2 + (\Omega^*)^2\right]$. Note that $D_0(u) > 0$ for all $u$ when $\Omega^* > 0$. 

Now let us determine the number of peaks in the magnitude of FRF, $|H(\omega)|$. To this end, differentiating Eq.~\eqref{eq2-5-2} with respect to $\omega$ and setting the derivative to zero gives
\begin{equation}
    \frac{\mathrm{d}|H_{0,kl}(\omega)|^2}{\mathrm{d}\omega} = -\frac{16|C|^2\Delta \omega^2 u \left[u^2 + (\Omega^*)^2 - \Delta \omega^2\right]}{D_0^2(u)}=0.
    \label{eq2-5-3}
\end{equation}
\begin{figure}[H]
	\makeatletter
	\renewcommand{\fnum@figure}{\textbf{Fig.} \thefigure.\@gobble}
	\makeatother
	\subfigure[]
	{
		\begin{minipage}[t]{0.5\linewidth}
			\centering
			\includegraphics[scale=0.57]{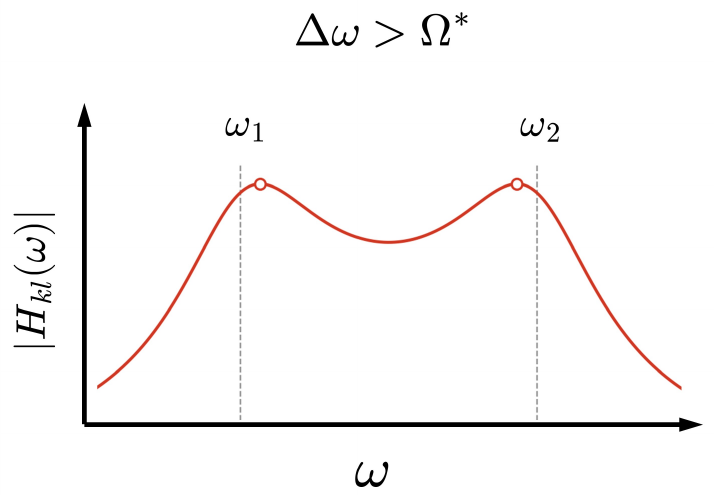}
			\label{fig2-2-a}
		\end{minipage}%
	}
	\subfigure[]
	{
		\begin{minipage}[t]{0.5\linewidth}
			\centering
			\includegraphics[scale=0.57]{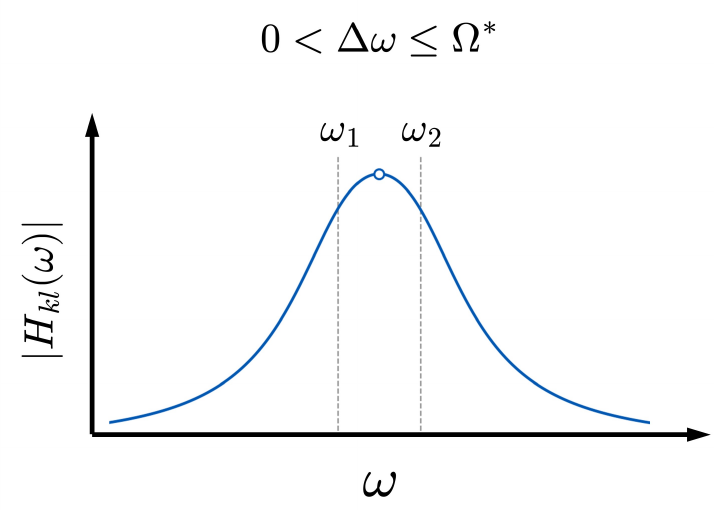}
			\label{fig2-2-b}
		\end{minipage}
	}
	\caption{Schematic illustration of separated and merged resonance peaks in the conventional FRF for the two-pole model in Eq.~\eqref{eq2-5-1}.
(a) Two distinct resonance peaks when $\Delta \omega>\Omega^*$.
(b) A single merged resonance peak when $0<\Delta \omega\le\Omega^*$.
The dashed vertical lines indicate the damped natural frequencies $\omega_1$ and $\omega_2$, and the open circles mark the local maxima of the FRF magnitude.}
\label{fig2-2}
\end{figure}
When $\Delta \omega > \Omega^* $, Eq.~\eqref{eq2-5-3} has three solutions: $u = 0,\ u = \pm \sqrt{\Delta \omega^2 - (\Omega^*)^2}$. The FRF has a local minimum at the first solution while there are local maximum at the other two, as shown in the schematic in Fig.~\ref{fig2-2}(a). Thus the FRF has two distinct resonance peaks when $\Delta \omega>\Omega^*$. 
In contrast, when $\Omega^* > \Delta \omega$, Eq.~\eqref{eq2-5-3} has only one solution $u=0$, which corresponds to a local maxima at $\omega = (\omega_1 + \omega_2)/2$. The FRF has a single local maximum, as shown in Fig.~\ref{fig2-2}(b), and the two modes appear as a single resonance peak in the conventional FRF. Thus the number of peaks depends on the relative values of difference in their natural frequencies $\Delta \omega$ and their modal decay rates $\Omega^*$. In the more general case of mapped transfer function considered here, similar calculations show that $|H_m(\omega;\Omega)|$ has two peaks if $\Delta \omega > |\Omega^* - \Omega|$. 

We next examine this general case to explain how the FRF over the complex frequency plane separates merged resonance peaks. Taking pole $p_1$ as an example, multiplying both sides of Eq.~\eqref{eq2-8} by $\widetilde{\omega}-p_1$ gives
\begin{equation}
    (\widetilde{\omega} - p_1)H_{kl}(\widetilde{\omega}) = C_1 + C_2 \frac{\widetilde{\omega} - p_1}{\widetilde{\omega} - p_2} + (\widetilde{\omega} - p_1)H_{kl,\mathrm{reg}}(\widetilde{\omega}).
    \label{eq2-5-5}
\end{equation}
Then, we obtain
\begin{equation}
    \lim_{\widetilde{\omega} \to p_1} (\widetilde{\omega} - p_1)H_{kl}(\widetilde{\omega}) = C_1 \neq 0.
    \label{eq2-5-6}
\end{equation}
As $\widetilde{\omega}$ approaches either pole, the magnitude $|H_{kl}(\widetilde{\omega})|$ tends to infinity, consistent with the singular behavior of a complex function at a pole.

The phase of $H_{kl}(\widetilde{\omega})$ can help distinguish genuine system poles from spurious poles caused by noise. By Cauchy's argument principle~\cite{stein2003complex}, the net phase change of a complex function along a counterclockwise closed contour enclosing a single simple pole and no zeros is $-2\pi$, provided that the contour does not pass through any poles or zeros. By determining the phase change in $H(\widetilde{\omega})$, we can distinguish true poles due to resonances from those induced due to noise.

\section{Results}
\label{Results}
In this section, we validate the feasibility of the proposed complex frequency mapping approach for directly extracting the natural frequencies of structures with closely spaced frequencies, whose FRF has merged resonance peaks. Our approach works without any prior modal information and is shown using both numerical simulations and experiments. In the numerical study, a two degree of freedom (2-DOF) mass-spring-damper system is considered. Owing to damping, the two modal resonance peaks merge in the conventional FRF and cannot be directly distinguished, whereas they appear as two distinct sharp peaks in the FRF over the complex frequency plane, from which the natural frequencies can be directly extracted. In the experiment, we construct a coupled cantilever-beam system, apply a single broadband excitation, and record its response. The FRF obtained through complex frequency mapping enables direct extraction of the natural frequencies of the two coupled bending modes of the coupled system. The extracted frequencies are further compared with those obtained using a conventional fitting algorithm to verify their accuracy.

\subsection{Numerical simulations}
\label{Numerical simulations}
To illustrate how the proposed concept works, we simulate the dynamic response of a 2-DOF mass-spring-damper system in MATLAB. The system parameters are chosen so that the two natural frequencies are closely spaced. 
Our simulation will show how the merged peaks in the conventional FRF can be resolved into two peaks in the FRF over the complex frequency plane.

\begin{figure}[H]
	\makeatletter
	\renewcommand{\fnum@figure}{Fig. \thefigure.\@gobble}
	\makeatother
	\centering
	\includegraphics[scale=0.32]{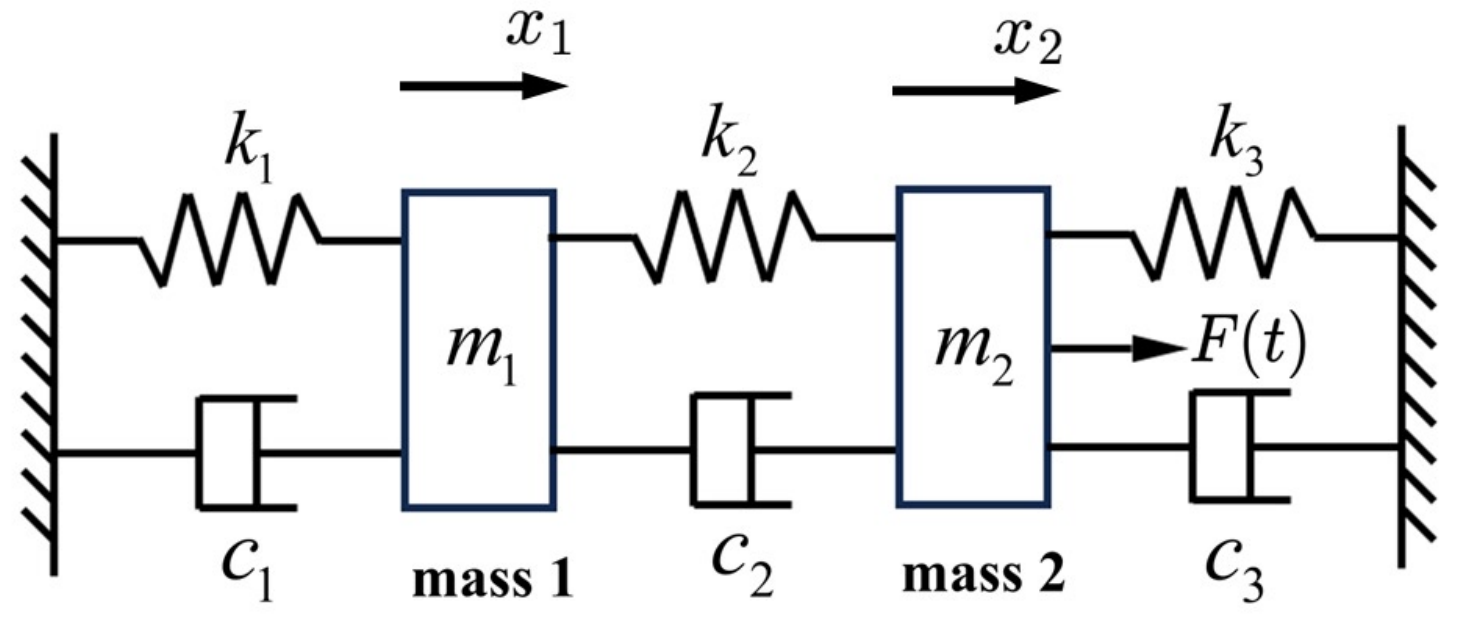}
	\caption{Two-degree-of-freedom mass-spring-damper system used in the numerical simulation. The excitation $F(t)$ is applied to mass 2, and the displacement of mass 1 is used as the actual output $x(t)$.}	
	\label{fig4-1}
\end{figure}

A schematic of the 2-DOF system is shown in Fig.~\ref{fig4-1}. The governing equation of motion of this system can be written as
\begin{equation} \label{eq4-1}
	\begin{bmatrix}
 m_1 & 0 \\
 0 & m_2
\end{bmatrix}\begin{bmatrix}
\ddot{x}_1 \\
\ddot{x}_2
\end{bmatrix}+\begin{bmatrix}
 c_1+c_2 & -c_2 \\
 -c_2 & c_2+c_3
\end{bmatrix}\begin{bmatrix}
\dot{x}_1 \\
\dot{x}_2
\end{bmatrix}+\begin{bmatrix}
 k_1+k_2 & -k_2 \\
 -k_2 & k_2+k_3
\end{bmatrix}\begin{bmatrix}
x_1  \\
x_2 
\end{bmatrix}=\begin{bmatrix}
0  \\
F(t) 
\end{bmatrix},
\end{equation}
where $x_1$ and $x_2$ are the displacements of masses 1 and 2, respectively.
An excitation is applied to mass 2, and the displacement $x_1(t)$ of mass 1 is taken as the actual system output for the calculation of the mapped output $z(t)$ and the FRF magnitude. The following excitation $F(t)$ is applied: 
\begin{equation} \label{eq4-2}
	F(t) = \begin{cases}
F_0\sin(\omega_c t/4)\sin(\omega_ct) & 0 \le t \le 4\pi/\omega_c \\
0 & 4\pi/\omega_c \le t \le t_{\text{final}}
\end{cases},
\end{equation}
where $\omega_c$ is the center frequency of $F(t)$, and $t_{\text{final}}$ is the total simulation duration. The parameter values used in this simulation are shown in Table~\ref{tab4-1}. Solving the undamped eigenvalue problem gives two natural frequencies: $\omega_{n,1}=42.84\ \mathrm{rad/s}$ and $\omega_{n,2}=44.99\ \mathrm{rad/s}$.
\begin{table}[ht]
\caption{System parameters in the simulation.}
\label{tab4-1}
\centering
\begin{tabular}{lccc}
\hline
Name & Symbol & Value & Unit \\ \hline
Mass 1 & $m_1$ & 1 & kg \\
Mass 2 & $m_2$ & 1 & kg \\
Stiffness 1 & $k_1$ & 1800 & N/m \\
Stiffness 2 & $k_2$ & 80 & N/m \\
Stiffness 3 & $k_3$ & 1900 & N/m \\
Damping coefficient 1 & $c_1$ & 3 & Ns/m \\
Damping coefficient 2 & $c_2$ & 0.4 & Ns/m \\
Damping coefficient 3 & $c_3$ & 2 & Ns/m \\
Force amplitude & $F_0$ & 1 & N \\
Center frequency & $\omega_c$ & 40 & rad/s \\ 
Total simulation time & $t_{final}$ & 2 & s \\ \hline
\end{tabular}
\end{table}

\begin{figure}[H]
	\makeatletter
	\renewcommand{\fnum@figure}{Fig. \thefigure.\@gobble}
	\makeatother
	\centering
	\includegraphics[scale=0.65]{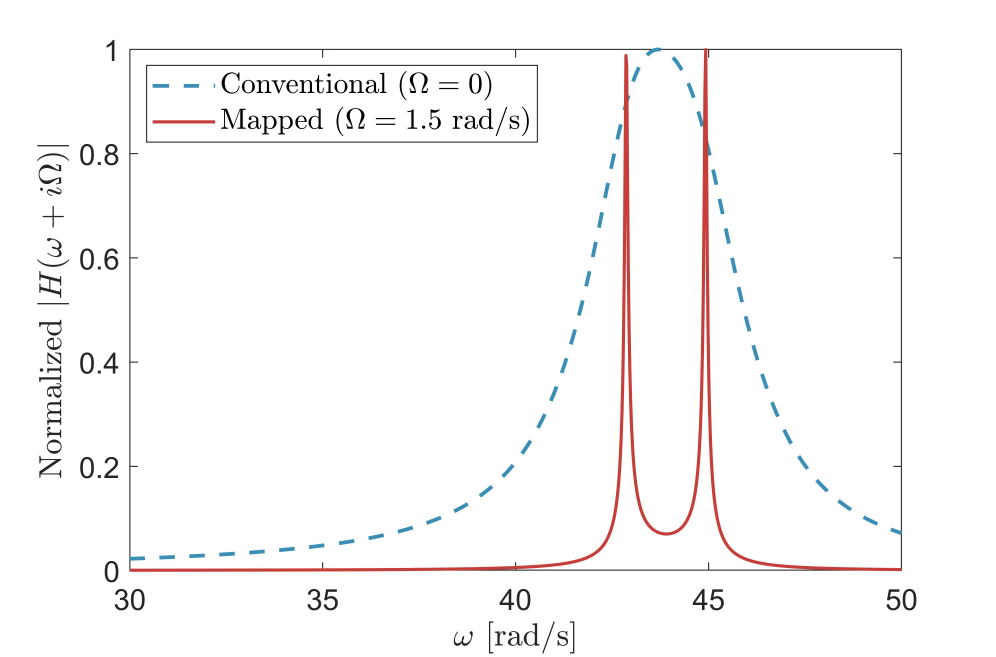}
	\caption{Normalized conventional and mapped FRF slices at $\Omega=0$ and $\Omega=1.5\ \mathrm{rad/s}$, respectively. The conventional FRF exhibits one merged resonance peak, whereas the mapped FRF slice resolves two distinct peaks near the theoretical modal frequencies.}	
	\label{fig4-2}
\end{figure}

The conventional FRF of the system is first calculated from the actual input and output. It is shown by the blue dashed curve in Fig.~\ref{fig4-2}. The two resonance peaks merge into a single broad peak. Although the peak lies near the two natural frequency values, direct peak picking from this slice cannot identify both these  natural frequencies.

For comparison, one representative mapped FRF, at $\Omega=1.5\ \mathrm{rad/s}$, is  shown by the red curve in Fig.~\ref{fig4-2}. Since $\Omega$ is close to the decay rates of both modes, the two resonance peaks then become much sharper and are separated from each other. The peak frequencies obtained from this slice are $42.86$ and $44.92\ \mathrm{rad/s}$, in close agreement with the two undamped natural frequencies. This result shows that a suitable mapping can recover the two  frequencies that are otherwise hidden in the conventional FRF.

\begin{figure}[H]
	\makeatletter
	\renewcommand{\fnum@figure}{Fig. \thefigure.\@gobble}
	\makeatother
	\centering
	\includegraphics[scale=0.65]{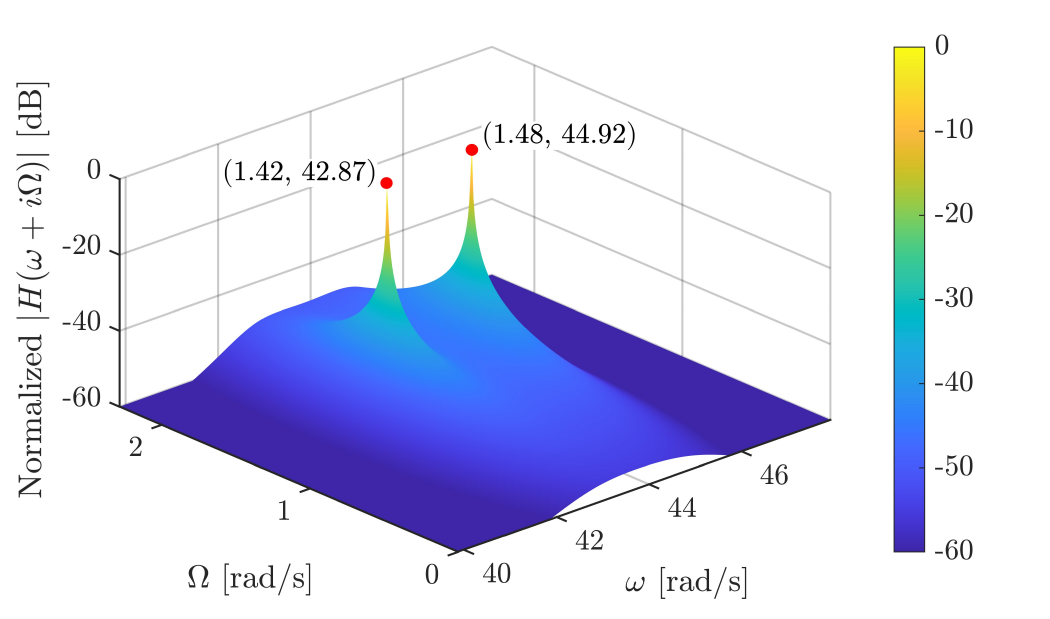}
	\caption{FRF over the complex frequency plane obtained by scanning the imaginary component $\Omega$. The conventional FRF is the boundary slice at $\Omega=0$. The merged resonance is resolved into two local peaks near $(\omega,\Omega)\simeq(42.87,1.42)$ and $(44.92,1.48)$, with $\Omega$ and $\omega$ in $\mathrm{rad/s}$.}	
	\label{fig4-3}
\end{figure}

However, in practical applications, the modal decay rates are unknown in the absence of prior information. Therefore, we scan $\Omega$ to reconstruct the complete FRF over the complex frequency plane. This scanning enables the separation of closely spaced resonance peaks and the extraction of the corresponding natural frequencies. Fig.~\ref{fig4-3} shows the resulting FRF over the complex frequency plane. The broad peak in the conventional slice becomes two local peaks in the complex frequency plane. Their coordinates are close to the poles of the system, $p_1\simeq 42.87+i1.42$ and $p_2\simeq 44.92+i1.48$, with the real and imaginary parts of the complex frequency reported in $\mathrm{rad/s}$. This result shows that for two resonance peaks that are originally merged in the conventional FRF, the FRF can distinguish them without requiring any prior information, and provide the complex frequency coordinates of all the modes. The real part of this coordinate corresponds to the damped natural frequency of each mode, while the imaginary part is related to $\zeta \omega_n$ of the mode, with $\omega_n$ and $\zeta$ being the natural frequency and modal damping ratio, respectively~\cite{li2025effective}.

\subsection{Experimental validation: setup and procedure}
\label{Experimental validations}
Next, a structure comprising two acrylic cantilever beams coupled together by a spring is used to validate the effectiveness of the proposed method. By adjusting the effective lengths of these two beams, their first bending mode's natural frequencies are  made slightly different. Under small amplitude excitation, the coupled cantilever structure can be regarded as a linear system; accordingly, two distinct modes exist in the vicinity of the natural frequencies of the two beams. We will show experimentally that due to material damping in acrylic, the resonance peaks of these two modes merge in the conventional FRF and therefore cannot be directly distinguished. Complex frequency mapping is used to construct a new FRF in the complex frequency plane from the excitation and displacement data obtained in a single experiment. The two modes are separated and then clearly identified in the FRF over the complex frequency plane.

\begin{figure}[H]
	\makeatletter
	\renewcommand{\fnum@figure}{Fig. \thefigure.\@gobble}
	\makeatother
	\centering
	\includegraphics[width=0.65\linewidth]{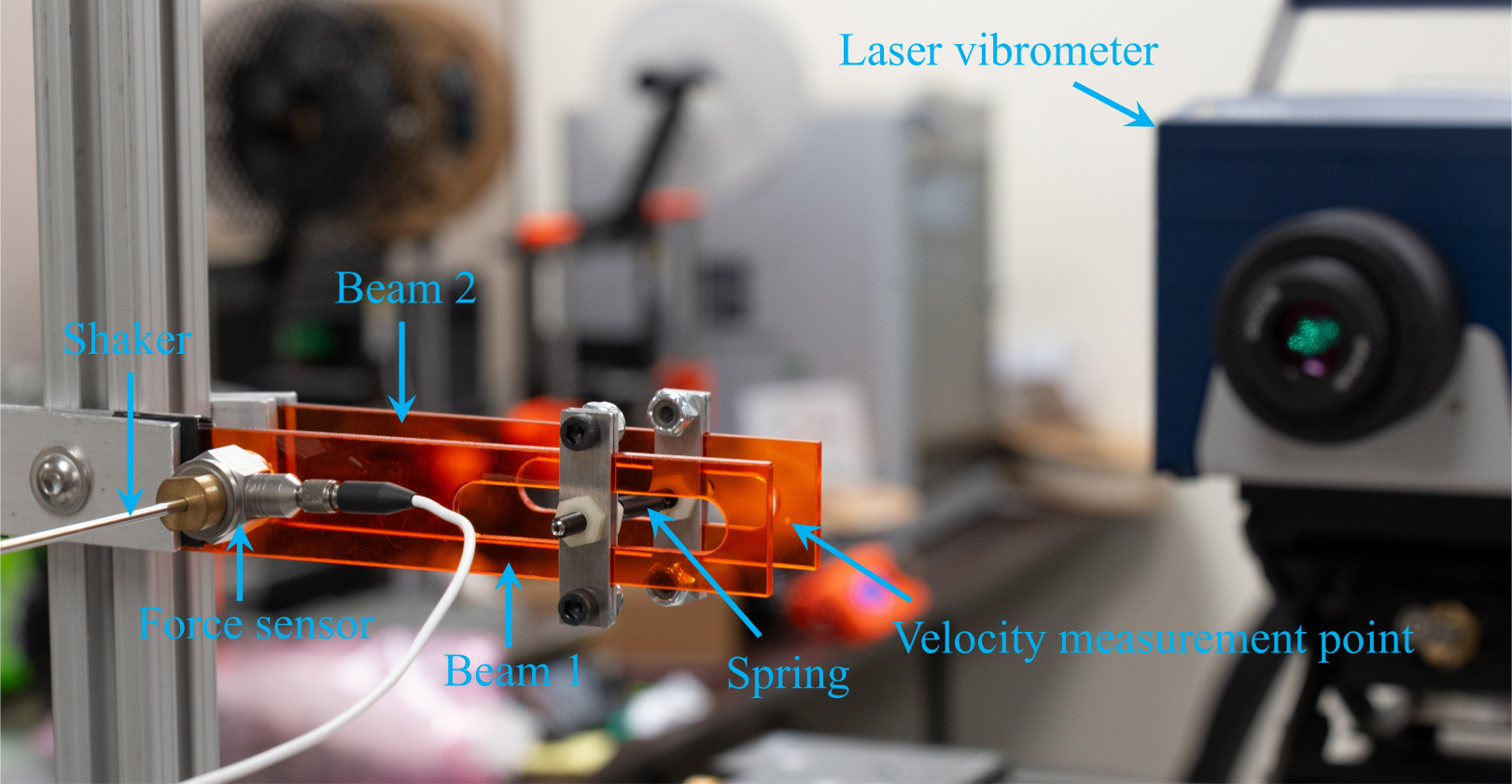}
	\caption{Experimental setup of the coupled acrylic cantilever beam system. The two beams are clamped at one end, coupled by a spring near the middle region. They have different effective lengths which result in two closely spaced first flexural modal frequencies. The excitation is applied through a shaker, the input force is measured by a force sensor, and the transverse velocity response is measured using a laser vibrometer.}
	\label{fig5-1}
\end{figure}

The setup is shown in Fig.~\ref{fig5-1}. The two cantilever beams are clamped at the same end and coupled through a spring near the midspan region. Beams 1 and 2 have identical widths and thicknesses of 24.80 mm and 2.56 mm, respectively. The effective length of beam 1 is 123.6 mm, whereas that of beam 2 is 117.9 mm. This difference in effective length is introduced to create a small difference between the first flexural natural frequencies of the two beams. An excitation is applied to beam 1 near the clamped end using an electrodynamic shaker (Labworks ET126HF) through a stinger rod. The applied force $F(t)$ is measured by a force sensor (SN LW58794) that is in contact with the beam at the excitation point, and recorded using an oscilloscope (KEYSIGHT EDUX1052A). Meanwhile, the vibration velocity near the free end of beam 2, in the out of plane direction normal to its surface, is measured using a single point laser Doppler vibrometer (Polytec VFX-I-160-G2). The measured response contains the combined contributions from two closely spaced flexural modes, since the two beams are connected by a coupling spring (McMaster-Carr 7383N235).

A broadband excitation is applied to the coupled beam structure so that the frequencies spanning the two close flexural modes are excited. These frequencies are estimated with the 1D dynamic Euler Bernoulli beam theory or via an impulse excitation. The prescribed excitation $F_s(t)$ is a sine windowed N/2-cycle tone burst centered at $\omega_c$, and it is expressed as
\begin{equation}
    F_s(t) = \begin{cases} 
    F_0\sin\left(\omega_ct/N\right)\sin(\omega_ct), & 0 \le t \le {N\pi}/{\omega_c}, \\ 
    0, & {N\pi}/{\omega_c} < t \le t_{\text{final}}.
\end{cases}
\end{equation}
Here $F_0$ is the amplitude of the excitation, $\omega_c$ is the central frequency of the excitation, and $N$ is an integer that controls the width of the window function. In practice, however, the excitation actually applied to the structure will not exactly coincide with the prescribed excitation $F_s(t)$ due to the impedance mismatch between the shaker, the stinger rod, and the structure. Therefore, in the subsequent analysis, the excitation data used is the signal $F(t)$ measured by the force sensor. The measured velocity is integrated in time to obtain the displacement $x(t)$. 

For the fixed input-output channel considered here, the channel indices are omitted. For the force signal $F(t)$ and the displacement signal $x(t)$, the conventional FRF is obtained by
\begin{equation}
    H_0(\omega)=\frac{X(\omega)}{F(\omega)}.
\end{equation}
For each $\Omega$, the mapped excitation and mapped displacement are calculated as
\begin{equation}
    F_{\mathrm m}(t;\Omega)=e^{\Omega t}F(t), \qquad z(t;\Omega)=e^{\Omega t}x(t).
\end{equation}
The corresponding mapped FRF $H_{\mathrm m}(\omega;\Omega)$ is then computed by taking the Fourier transforms of $F_{\mathrm m}(t;\Omega)$ and $z(t;\Omega)$, which yields
\begin{equation}
    H_{\mathrm m}(\omega;\Omega)=\frac{Z(\omega;\Omega)}{F_{\mathrm m}(\omega;\Omega)}.
\end{equation}
Then, scanning $\Omega$ and combining the resulting $H_m(\omega;\Omega)$ yields the FRF $H(\omega+i\Omega)$ over the complex frequency plane. We remark here that $H(\omega+i\Omega)$ is equivalent to the ratios of Laplace transforms of the measured displacement and force signals, with the frequencies defined appropriately, \textit{i.e.,} the Laplace transform frequency differs by a factor $i$ from $\widetilde{\omega}$. 

\subsection{Experimental results and analysis}
\label{Case study}

\begin{figure}[H]
	\makeatletter
	\renewcommand{\fnum@figure}{\textbf{Fig.} \thefigure.\@gobble}
	\makeatother
	\subfigure[]
	{
		\begin{minipage}[t]{0.5\linewidth}
			\centering
			\includegraphics[scale=0.57]{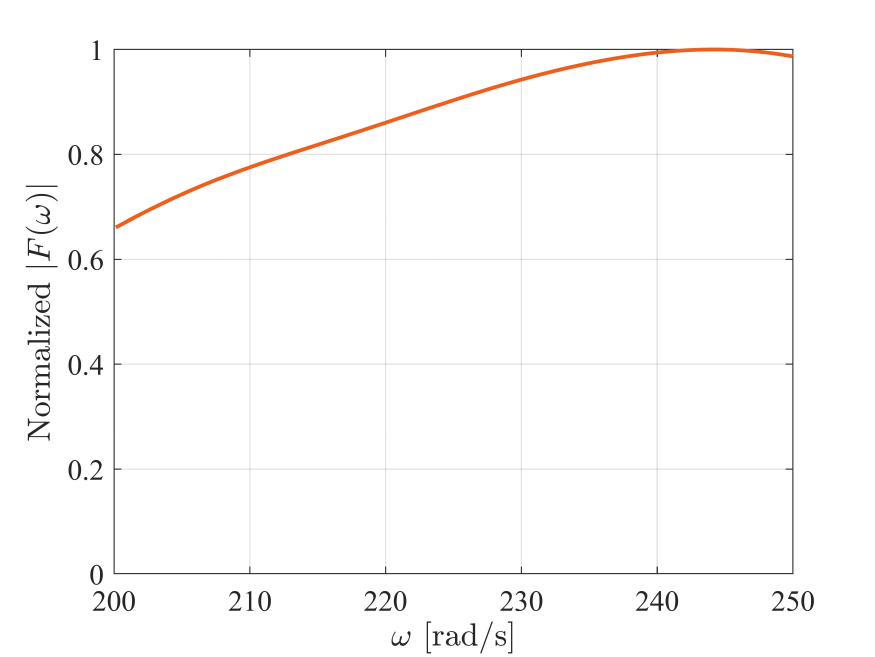}
			\label{fig5-2-a}
		\end{minipage}%
	}
	\subfigure[]
	{
		\begin{minipage}[t]{0.5\linewidth}
			\centering
			\includegraphics[scale=0.57]{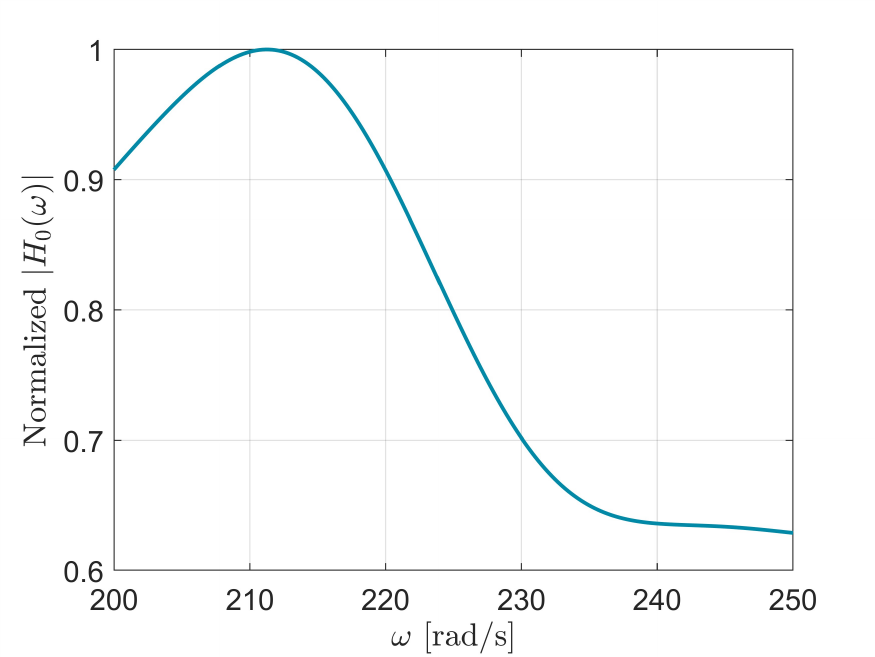}
			\label{fig5-2-b}
		\end{minipage}
	}
	\caption{Applied force spectrum and conventional experimental FRF of the coupled cantilever beam system.
(a) Fourier magnitude spectrum of the measured excitation force, $|F(\omega)|$.
(b) Conventional FRF magnitude at $\Omega = 0$.
Each curve is normalized by its own maximum value within the displayed frequency range of $200$--$250~\mathrm{rad/s}$.
The conventional FRF shows a broad resonance feature, but the two modal contributions are not clearly separated.}
	\label{fig5-2}
\end{figure}

The natural frequencies of the beams are first determined through separate impact tests. In this experiment, we set $F_0=0.046$ N, $\omega_c=251$ rad/s, $N=6$ and $t_{\text{final}}=0.32$ s. These values of $\omega_c$ and $N$ ensure that the excitation spectrum covers the first bending natural frequencies of both cantilever beams, while the value of $F_0$ ensures that the response of the coupled cantilever structure under this excitation remains linear. The spectrum of the applied force and the conventional FRF obtained from the measured data are shown in Fig.~\ref{fig5-2-a} and Fig.~\ref{fig5-2-b} respectively. For clarity, each curve is normalized by its maximum value in the displayed frequency range. It can be seen that the conventional FRF contains a broad resonance feature in the frequency range of interest. The system is designed to have two closely spaced first flexural modes. Their resonance peaks merge into a single peak at $\omega\approx 212$ rad/s in the conventional FRF. Closely spaced natural frequencies and the presence of damping make it difficult to identify the individual modal contributions by direct peak picking.

\begin{figure}[H]
	\makeatletter
	\renewcommand{\fnum@figure}{\textbf{Fig.} \thefigure.\@gobble}
	\makeatother
	\subfigure[]
	{
		\begin{minipage}[t]{0.5\linewidth}
			\centering
			\includegraphics[scale=0.72]{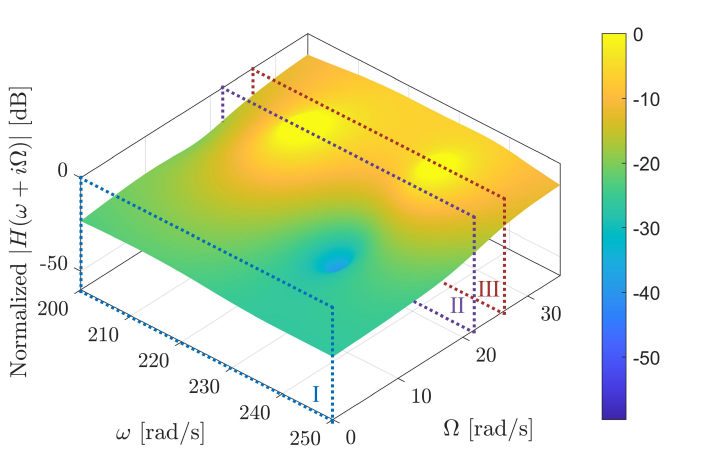}
			\label{fig5-3-a}
		\end{minipage}%
	}
	\subfigure[]
	{
		\begin{minipage}[t]{0.5\linewidth}
			\centering
			\includegraphics[scale=0.72]{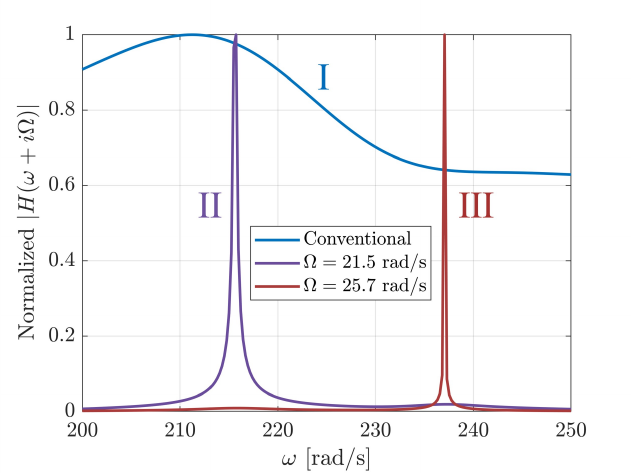}
			\label{fig5-3-b}
		\end{minipage}
	}
	\caption{Experimental complex frequency mapping image of the coupled cantilever beam system. (a) FRF over the complex frequency plane reconstructed by scanning the imaginary component $\Omega$. The dotted planes indicate the representative FRF slices selected for comparison. (b) Representative FRF slices at $\Omega=0$, $\Omega=21.5\ \mathrm{rad/s}$, and $\Omega=25.7\ \mathrm{rad/s}$. The mapped slice with $\Omega=21.5\ \mathrm{rad/s}$ has an amplified peak at $\omega=215.7$ rad/s, while the mapped slice with $\Omega=25.7\ \mathrm{rad/s}$ has an amplified peak at $\omega=237.0$ rad/s.}
	\label{fig5-3}
\end{figure}

We then scan the imaginary frequency $\Omega$ and reconstruct the magnitude of FRF $|H(\omega+i\Omega)|$ over the complex frequency plane. It is shown in Fig.~\ref{fig5-3-a}. Fig.~\ref{fig5-3-b} shows three representative FRF slices extracted from Fig.~\ref{fig5-3-a}. Slice I is the magnitude of the conventional FRF at $\Omega=0$. Slices II and III correspond to two nonzero values of imaginary frequency, $\Omega=21.5\ \mathrm{rad/s}$ and $\Omega=25.7\ \mathrm{rad/s}$, respectively. These $\Omega$ values are close to the two peaks in the magnitude of FRF $|H(\omega+i\Omega)|$ in Fig.~\ref{fig5-3-a}. The conventional FRF contains only a broad resonance feature in the frequency range of interest. After mapping with $\Omega=21.5\ \mathrm{rad/s}$, the resonance peak of one mode becomes significantly sharper near $\omega=215.7$ rad/s, as shown by slice II. When $\Omega$ is increased to $25.7\ \mathrm{rad/s}$, the resonance peak of the other mode becomes strongly sharper near $\omega=237.0$ rad/s, as shown by slice III. The two modal contributions are therefore distinguished by complex frequency coordinates, although their peaks overlap in the conventional FRF. In addition, for this case, we examine the phase variation of $H(\omega+i\Omega)$ along counterclockwise circular paths of radius 10 rad/s centered at each of the two poles. The phase change around each pole is $-2\pi$, indicating that the two poles identified from $|H(\omega+i\Omega)|$ are genuine poles of the system rather than spurious poles induced by noise.

To further demonstrate the effectiveness and feasibility of the proposed method, a conventional frequency domain rational FRF curve-fitting analysis \cite{richardson1982parameter} is performed on the measured conventional FRF. The fitting is conducted over the target frequency band of 200--250 rad/s, which covers the broad merged resonance observed in the conventional FRF. A two mode pole-residue model is used to fit the conventional FRF, and the fitted poles are compared with the pole results extracted from the FRF over the complex frequency plane. The pole results are shown in Table~\ref{tab:exp_curve_fit}. For the same two modes, the conventional fitting gives the poles' coordinates $(\Omega_r^*,\omega_r)$ as $(21.5,\ 219.7)$ and $(25.7,\ 233.1)$, with the decay rates and the angular frequencies in $\mathrm{rad/s}$. For a scan increment of $0.1\ \mathrm{rad/s}$ in $\Omega$, the amplitude decay rate obtained by conventional curve fitting coincides with both decay rate coordinates obtained through complex-frequency mapping, yielding zero discrepancy between the two methods at this resolution. The frequency differences are $-4.0$ rad/s and $3.9$ rad/s for the two modes, which correspond to relative differences of approximately 1.8\% and 1.7\%, respectively. It should be noted that the rational FRF curve fitting method requires prior knowledge of the number of modes in a given frequency range.
\begin{table}[H]
	\centering
	\caption{Comparison between the conventional two mode rational FRF curve fitting result and the complex frequency mapping result. The coordinates are listed as $(\Omega_r^*,\omega_r)$, with $\Omega_r^*$ and $\omega_r$ in $\mathrm{rad/s}$. The differences $\Delta\Omega_r^*$ and $\Delta\omega_r$ are calculated as the mapping results minus the curve-fitting results.}
	\label{tab:exp_curve_fit}
	\renewcommand{\arraystretch}{1.25}
	\begin{tabular}{ccccc}
		\toprule
		Mode 
		& Our method
		& FRF curve fitting 
		& $\Delta\Omega_r^*$ 
		& $\Delta\omega_r$ \\
		& $\mathrm{rad/s}$ 
		& $\mathrm{rad/s}$ 
		& $\mathrm{rad/s}$ 
		& $\mathrm{rad/s}$ \\
		\midrule
		1 & (21.5, 215.7) & (21.5, 219.7) & 0.0 & -4.0 \\
		2 & (25.7, 237.0) & (25.7, 233.1) & 0.0 & 3.9 \\
		\bottomrule
	\end{tabular}
\end{table}

These experimental results validate the accuracy of the proposed method. They demonstrate that our approach can be implemented using a single set of broadband measured input-output data from an actual mechanical structure. More importantly, they show that the FRF over the complex frequency plane provides information that is not directly accessible from the conventional FRF alone. These results demonstrate the potential of the complex frequency mapping to be used as a practical tool for directly estimating the modal properties of closely spaced modes in structures.

\section{Conclusions}
\label{Conclusions}

We developed a complex frequency mapping method to directly and accurately identify the natural frequencies associated with merged resonance peaks in conventional FRFs of damped linear mechanical systems. This method constructs a new FRF over the complex frequency plane from a single broadband input-output measurement without requiring prior modal parameters or iterative curve fitting.
The proposed framework reconstructs a family of mapped transfer functions parametrized by the imaginary component of the complex frequency through a post-processing operation. In this way, the conventional FRF is extended to the FRF over the complex frequency plane. Resonance peaks merged in conventional FRFs are resolved in the new FRF, enabling direct extraction of the modal natural frequencies without iterative curve fitting or repeated measurements.

As $\Omega$ is scanned, the mapped resonance peaks associated with different
modes become sharper near their respective poles.
The narrower peaks and the additional amplitude decay rate coordinate
make it possible to distinguish modal contributions whose resonance peaks
overlap in the conventional FRF.
The peak coordinates then provide direct estimates of the damped natural
frequencies and modal decay rates. Numerical simulation of the 2-DOF system and experiment on the coupled cantilever-beam system demonstrate that the FRF over the complex frequency plane separates resonance peaks that overlap in the conventional FRF. 
The frequency values predicted by our procedure from experimental data differ from those obtained using rational FRF fitting by less than 2\%.

The complex frequency mapping-based FRF provides a new direct way to reveal modal information that is otherwise hidden in conventional frequency response measurements. The results are relevant to  vibration-based system identification, structural health monitoring, sensing, and nondestructive evaluation, especially for systems in which damping, closely spaced modes, or non-classical modal interactions make conventional resonance-peak identification difficult.

\section*{Acknowledgements}
WL, MAS, and RKP gratefully acknowledge support from NSF grant 2503599.

\bibliography{bibref}
\bibliographystyle{unsrt}
\end{document}